# Exchange Coupling Stabilizes Interfacial Spin Chirality in Manganite–Ruthenate Heterostructures

Haoming Ling[1,3], Zhixiong Deng[2], Enling Wang[1,3], Kai Hu[1], Qiangtao Sui[1], Zixin Fan[1,3], Feng Ran[1,3], Yi Jiang[1,3], Lingyuan Kong[1], Dingyi Li[1,3], Shaojie Tai[1,3], Yan Liang[1], Pan Chen[1], Zhaoliang Liao[2], Zhen Wang[2], and Jiandi Zhang[1,3*]

[1] *Beijing National Laboratory for Condensed Matter Physics, Institute of Physics, Chinese Academy of Sciences, Beijing 100190, China*

[2] *School of National Synchrotron Radiation Laboratory, University of Science and Technology of China, Hefei 230026, China*

[3] *College of Physics, University of Chinese Academy of Sciences, Beijing 100190, China*

*Corresponding author E-mail: jiandiz@iphy.ac.cn

## ABSTRACT

**Hall anomalies in magnetic oxides can signal chiral spin textures or merely topologically trivial magnetic inhomogeneity, complicating the identification of genuinely topological phases. Using manganite–ruthenate heterostructures and a minor-loop scheme, we identify a topological Hall effect (THE)-like response that resides at the interface and arises from a noncoplanar spin component with finite local scalar chirality—a spin structure stabilized by the interfacial magnetic coupling and absent in either constituent alone. The response is sensitive to stacking order and interface structure and appears only within a narrow temperature window; by engineering the interfacial asymmetry, it can be switched from a conventional anomalous Hall regime to a THE-like response, establishing interfacial magnetic coupling as a design principle for topological magnetism in oxide heterostructures.**

*Introduction*—Noncoplanar spin textures steer itinerant electrons through local exchange coupling, converting the real-space geometry of the magnetic moments into a measurable transport response. Microscopically, noncoplanarity is quantified by the scalar spin chirality $\chi_{\mathrm{ijk}} = \boldsymbol{S}_{\mathrm{i}} \cdot (\boldsymbol{S}_{\mathrm{j}} \times \boldsymbol{S}_{\mathrm{k}})$ of three neighboring moments $\boldsymbol{S}_{\mathrm{i}}$, $\boldsymbol{S}_{\mathrm{j}}$, and $\boldsymbol{S}_{\mathrm{k}}$; the additional transverse voltage it generates beyond the ordinary and anomalous Hall contributions is the topological Hall effect (THE) [1–6]. Macroscopically, the THE appears as an antisymmetric hump–dip pair on the anomalous Hall loop, confined to a limited field–temperature window and vanishing at full magnetic saturation. It is most cleanly understood in the adiabatic limit, where electrons track a smoothly varying texture—exemplified by the skyrmion

lattice—and experience its spatially averaged chirality as an emergent magnetic field. Neither smooth variation nor topological winding is essential, however: even a microscopic noncoplanar cluster can deflect electrons via chirality-induced skew scattering, yielding a Hall contribution with the same symmetry [5]. A finite local $\chi_{ijk}$ therefore need not signal a protected topological charge; it may equally arise from a metastable or spatially inhomogeneous noncoplanar state with no long-range skyrmion order [6,7].

Correlated oxide heterostructures offer broad control over interfacial exchange, magnetic anisotropy, spin–orbit coupling, and lattice symmetry [8–12]. Several platforms—many based on $SrRuO_3$ (SRO)—show tunable THE-like responses [13–19], alongside magnetic-probe evidence of skyrmions, chiral correlations, and spin-crystal orders [20–26]. SRO's appeal—itinerant ferromagnetism, strong anisotropy and spin–orbit coupling, and a large intrinsic anomalous Hall effect (AHE) [27–33]—also complicates interpretation: a full Hall loop merges the SRO AHE, other anomalous components, and any chiral term into one trace, revealing neither their number nor their switching sequence. Near coercive fields—precisely where a chiral term is expected—multicomponent AHE, inhomogeneity, switching dynamics, strain relaxation, and planar Hall mixing all generate humps [7,30–44] as byproducts of reversal rather than fingerprints of chirality. A full loop thus can neither establish an SRO origin nor separate a chiral contribution from conventional inhomogeneity.

Minor loops and other history-dependent protocols supply the arbitration that a full loop cannot [35,37–39,44,45], since each interpretation predicts a distinct evolution of the hump with sweep history. If the anomaly reflects inhomogeneity, as in the two-component AHE construction of Ref. [45], raising the turning field drives partial, then complete, reversal of the two components; the hump should then grow and shift smoothly with the switched fractions and reproduce exactly on repeated excursions to the same turning field. If it instead reflects a chiral contribution stabilized only within a metastable magnetic configuration, the hump should be pathway-selected—emerging once the reversal branch that nucleates (or erases) that configuration is traversed, and absent on loops that never enter it. *Turning-field dependence thus discriminates directly: smooth switched-fraction scaling signals inhomogeneity, whereas a threshold-like, history-gated onset signals a metastable chiral configuration*. This distinction is especially valuable at oxide interfaces, where competing anisotropies and antiparallel exchange can produce exchange-spring-like reversal without a second macroscopic magnetic phase [46–52]; even such subtle single-phase inhomogeneity must be excluded before a chiral origin can be claimed.

Here we apply this history-dependent strategy to epitaxial $La_{0.78}Ca_{0.22}MnO_3/SrRuO_3$ (LCMO/SRO) heterostructures epitaxially grown on $SrTiO_3$ (STO) (001) substrate, whose two constituents play complementary roles: SRO supplies strong spin–orbit coupling, out-of-plane (OOP) anisotropy, and the dominant conventional Hall background, while ultrathin LCMO—highly sensitive to thickness, stoichiometry, and interfacial boundary conditions [53–56]—provides predominantly in-plane (IP) Mn moments and an antiparallel exchange boundary. Direct Mn–Ru coupling thus naturally enables nonrigid spin reorientation [46–52,57], and we attribute the Hall anomaly to this coupled interfacial state, not to either constituent alone. Rather than following the switched-fraction evolution of an independent two-component AHE model, the anomaly emerges only after the reversal path traverses a specific field region and is selected by stacking order, layer thickness, and direct interfacial contact. Together with atomic-resolution structural measurements and sweep-direction-dependent locking between Hall and magnetic features, these observations identify a field-driven interfacial spin reconstruction that, within a scalar-chirality mechanism, acquires a noncoplanar component—establishing LCMO/SRO as a concrete realization of interfacial chiral magnetism and history-dependent transport as a practical discriminator against conventional mimics.

*History-dependent Hall response*—In a magnetic heterostructure with trivial two-component AHE case, the Hall resistivity is usually decomposed as $\rho_{xy}(H) = R_o H + aR_{A1}(M_1)M_1 + bR_{A2}(M_2)M_2$, where $R_{\mathrm{o}}H$ is the ordinary Hall resistivity, $R_{A1,2}(M_{1,2})M_{1,2}$ represent the two independent magnetization loops for the two magnetic components with different coercive fields $H_{\mathrm{c1}} < H_{\mathrm{c2}}$ and different AHE weights. While in a system with noncoplanar spin textures, $\rho_{xy}(H) = R_o H + R_A(M)M + \rho_{xy}^{THE}$, where $\rho_{xy}^{THE}$ is the fingerprint for THE in addition to the AHE term $R_A(M)M$. As schematically shown in Fig. 1(a), both scenarios can provide a full Hall loop with the apparent antisymmetric humps. Under the minor-loop scheme and for a system with two-component case [45], humps arise from the superposition of two independently switching components, so minor loops need not preserve their full-loop positions or profiles [Fig. 1(b)]. In the illustrated AHE+THE model, the anomaly can instead be only partially recovered, while the recovered portions remain confined to the characteristic field regions and follow the corresponding full-loop branches [Fig. 1(c)]. The AHE+THE interpretation invokes noncoplanar spins with finite scalar chirality, ($\chi_{ijk} = \boldsymbol{S}_i \cdot \left(\boldsymbol{S}_j \times \boldsymbol{S}_k\right) \neq 0$) [Fig. 1(d)]. The solid angle ($\boldsymbol{\Omega}_{\mathbf{ijk}}$) subtended by these spins sets the geometric phase acquired by carriers whose spins follow the local magnetic moments, providing a microscopic route to an additional Hall response without requiring a topologically protected spin texture.

This distinction provides a basis for examining the Hall response of epitaxial LCMO/SRO heterostructures, whose interfacial structure is illustrated schematically in Fig. 1(e) (see the Supplemental Material [58] for details of sample preparation). For the LCMO(8 u.c.)/SRO(40 u.c.) sample, the temperature-dependent magnetization $M(T)$ [Fig. 1(f)], together with its derivative $\mathrm{d}M/\mathrm{d}T$, reveals a single, well-defined transition at ~146 K with no detectable second anomaly; the thermomagnetic response thus shows no resolved signature of multiple-component ferromagnetism.

The minor-loop measurements further test this interpretation through the field-history dependence of the anomaly.

Figure 1(g) shows full and minor Hall loops measured at 90 K, with turning fields selected to sample reversal paths before, within, and beyond the hump and main AHE switching regions. A turning field ($\boldsymbol{\mu}_0\boldsymbol{H}_{\text{turn}}$) of 0.10 T does not recover the anomaly. Deeper excursions progressively access the hump regions, allowing partial recovery of the features while the recovered portions follow the corresponding full-loop branches after accounting for these offsets. Once fully activated, their field, width, and amplitude remain essentially unchanged within experimental resolution. Field history thus controls the recovery of the anomaly while preserving its characteristic profile, in contrast to the evolving superposition of independently switching AHE components illustrated in Fig. 1(b). This agreement with the AHE+THE model in Fig. 1(c), together with the single dominant thermomagnetic transition, supports a genuine THE-like contribution superimposed on the AHE background in the LCMO/SRO heterostructure.

*Interface selectivity*—LCMO(10)/SRO(40) exhibits a THE-like contribution between 70 and 90 K [Fig. 2(a)]. As shown in Fig. 2(b), at a fixed SRO thickness, detectable THE-like anomalies occur only within a narrow region of temperature and LCMO thickness near the AHE sign-reversal boundary. The background of this map schematically represents the evolution of the AHE, while the stars mark the measured THE-like responses, corresponding to LCMO thicknesses of 8, 10, 20, 30, and 40 u.c. at a fixed SRO thickness of 40 u.c. The continuous background coloring is neither an interpolation of the measured THE intensity nor evidence of a finite signal at unsampled points. Longitudinal transport data and the full Hall series are provided in Figs. S5 and S6 in SM.

Interestingly, the reversed SRO(40)/LCMO(10) stack still exhibits an AHE sign change between 30 and 50 K, yet without any comparable THE-like hump [Fig. 2(c)]. Additional reversed-stack controls confirm the same absence of a hump (Fig. S7 in the SM). Inserting a 3-u.c. STO spacer eliminates the THE-like humps in both stacking sequences, whereas the overall AHE behavior—including the sign changes—remains essentially unchanged [Figs. 2(d)–2(f)]. The STO spacer interrupts the direct Mn–O–Ru exchange [57] and, at the same time, modifies the interfacial bonding and octahedral connectivity; both perturbations act at the interfaces. Taken together, these observations indicate that the emergence of the THE-like humps is governed by the interfacial coupling rather than by the magnetic structures of the two individual constituents. Consistent with this picture, the saturated anomalous Hall resistivities of the spaced heterostructures evolve similarly, with sign-crossover temperatures differing by only ∼5 K. The disappearance of the humps, despite the persistence of the conventional AHE, thus supports the central role of interfacial coupling in stabilizing the proposed noncoplanar state.

*Asymmetric interface structure*—Both stacking sequences are coherently epitaxial [Figs. S2 and S3]. Their Mn $L_{2,3}$ edges show no detectable rigid shift, whereas subtle O K pre-edge differences indicate modified bonding or hybridization [Fig. S4]. A dominant stacking-induced Mn-valence change is therefore not supported within the measurement resolution. Element-resolved maps confirm the reversed chemical sequence, and the out-of-plane (OOP) profiles compare spacing extracted independently from A-site and B-site columns. The OOP spacing profiles differ markedly [Fig. 3]. For LCMO grown on SRO, the functional interface evolves over only one to two unit cells; broader relaxation occurs at the underlying SRO/STO boundary. In contrast, SRO grown on LCMO relaxes gradually over several unit cells on the SRO side. Measured on 20-u.c. specimens, these profiles establish the stacking-dependent interfacial motif rather than the detailed spacing at each transport thickness.

Broken bond-centered inversion symmetry at the boundary permits antisymmetric exchange [59]. The localized interface also provides a distinct environment for confined spin reconstruction, consistent with the broader role of structural symmetry in chiral responses of oxides [13,15,18–20,25,26,60]. Although strain and structural gradients can themselves alter Hall transport [40,61], the structural comparison here acquires its significance in combination with the history and spacer controls. Compared with the gradual relaxation on the SRO side of SRO/LCMO, the abrupt structural change at the LCMO/SRO interface may strengthen symmetry-breaking distortions and hence the local Dzyaloshinskii–Moriya interaction (DMI), favoring a confined noncoplanar reconstruction stabilized jointly by DMI, Mn–Ru coupling, and competing anisotropies.

*Magnetic reconstruction*—For LCMO(20)/SRO(40), OOP magnetic hysteresis loops [$m(H)$] recorded between 50 and 80 K display a bump/dip pair near $\mu_0 H = \pm 0.015$ T, while the corresponding IP magnetic hysteresis loops exhibit comparatively smooth reversal [Figs. S8(a) and S8(b)]. At 60 K, the onset of bump/dip feature in the OOP magnetic hysteresis loops occurs near the IP coercive field for both sweep directions [Figs. S8(c) and S8(d)]. This correspondence suggests that field-driven reversal of Mn magnetic moments reorients the interfacial Ru moments through antiparallel coupling. Competition between this interfacial coupling and the OOP anisotropy of SRO favors nonrigid, exchange-spring-like canting [see the schematic in Fig. S8(e)] [46–52,57]. Within this picture, the noncoplanar configuration is stabilized by interfacial Mn–Ru coupling acting in concert with competing anisotropies and symmetry-allowed chiral interactions. A noncoplanar configuration additionally requires azimuthal misalignment between the in-plane spin components, since exchange-spring canting alone can remain coplanar.

Figure 4 further compares Hall resistance, OOP magnetic moment $m(\mu_0 H)$ and $\mathrm{d}m/\mathrm{d}(\mu_0 H)$ at 60 K for LCMO(20 u.c.)/SRO(40 u.c.), with $R_{\mathrm{xy}}$ in the upper panels and $m(\mu_0 H)$ and $\mathrm{d}m/\mathrm{d}(\mu_0 H)$ in the lower panels. The THE-like hump/dip near $\mu_0 H \approx \mp 0.30$ T accompany the $\mathrm{d}m/\mathrm{d}(\mu_0 H)$ maximum. The negative low-field $\mathrm{d}m/\mathrm{d}(\mu_0 H)$ dip near $\mu_0 H \approx \mp 0.005$ T reflects the exchange-spring-like effect mentioned above. Thus, the comparison resolves two field scales: the low-field one is related to exchange-spring-like response; the other is for the stabilization of noncoplanar configuration, giving rise to a large magnetic-moment response, which is reflected in a maximum of $\mathrm{d}m/\mathrm{d}(\mu_0 H)$, and simultaneously providing the intrinsic magnetic field for generating the THE-like Hall response.

Such a coupling-stabilized noncoplanar state can contribute to Hall transport through the scalar spin chirality $\chi_{\mathrm{ijk}} = \boldsymbol{S}_{\mathrm{i}} \cdot (\boldsymbol{S}_{\mathrm{j}} \times \boldsymbol{S}_{\mathrm{k}})$ [Fig. 1(d)]. Together with the pairwise spin correlations, $\chi_{\mathrm{ijk}}$ determines the oriented solid angle $\Omega_{\mathrm{ijk}}$. In the adiabatic limit, a conduction electron whose spin tracks the local moments acquires a geometric (Berry) phase $\Omega_{\mathrm{ijk}}/2$, which acts as an emergent magnetic flux. Spatial averaging of the emergent field component normal to the film then yields a topological Hall contribution $\rho_{\mathrm{xy}}{}^{\mathrm{THE}} \simeq P R_0 \langle B_{\mathrm{em}}^{z} \rangle$ [1–4,62–64], where $P$ is the carrier spin polarization and $R_0$ the ordinary Hall coefficient (see the SM for details). Depth-dependent canting alone is insufficient: a finite normal flux additionally requires an in-plane spin texture whose contributions do not cancel upon spatial averaging.

Taken together, these constraints point to a field-driven interfacial reconstruction: the THE-like anomaly is gated by reversal history, selected by the stacking sequence, suppressed by a spacer layer, and correlated with magnetic features in both sweep directions. A transient noncoplanar state, stabilized at the interface by the competition between interfacial coupling and magnetic anisotropy, offers a consistent microscopic interpretation. Its confinement to a finite temperature window then follows naturally: at higher temperatures the interfacial coupling weakens, whereas at lower temperatures the intermediate state is suppressed — in either limit the Hall anomaly vanishes (see SM).

*Summary*—By constructing heterostructures with two distinct anisotropic magnetic oxides and exploiting minor loop scheme, we have identified a THE-like response arising from an interface noncoplanar magnetic configuration with finite local scalar chirality—a spin structure stabilized by the interfacial magnetic coupling. The response strongly depends on stacking order, interface structure, and appears only within a narrow temperature window. Through interfacial asymmetric engineering, it can be switched from a conventional anomalous Hall regime to a THE-like response, establishing interfacial magnetic coupling as a design principle for topological magnetism in oxide heterostructures.

*Acknowledgments*—This work was supported by the National Key Research and Development Program of China (Grant No. 2022YFA1403000) and the National Natural Science Foundation of China (Grant Nos. 12250710675 and U23A20366).

*Data availability*—The data that support the findings of this study are available from the corresponding author upon reasonable request.

## References

[1] J. Ye, Y. B. Kim, A. J. Millis, B. I. Shraiman, P. Majumdar, and Z. Tešanović, Berry phase theory of the anomalous Hall effect: Application to colossal magnetoresistance manganites, Phys. Rev. Lett. **83**, 3737 (1999).

[2] Y. Taguchi, Y. Oohara, H. Yoshizawa, N. Nagaosa, and Y. Tokura, Spin chirality, Berry phase, and anomalous Hall effect in a frustrated ferromagnet, Science **291**, 2573 (2001).

[3] P. Bruno, V. K. Dugaev, and M. Taillefumier, Topological Hall effect and Berry phase in magnetic nanostructures, Phys. Rev. Lett. **93**, 096806 (2004).

[4] M. Onoda, G. Tatara, and N. Nagaosa, Anomalous Hall effect and skyrmion number in real and momentum spaces, J. Phys. Soc. Jpn. **73**, 2624 (2004).

[5] H. Ishizuka and N. Nagaosa, Spin chirality induced skew scattering and anomalous Hall effect in chiral magnets, Sci. Adv. **4**, eaap9962 (2018).

[6] N. Nagaosa and Y. Tokura, Topological properties and dynamics of magnetic skyrmions, Nat. Nanotechnol. **8**, 899 (2013).

[7] G. Kimbell, C. Kim, W. Wu, M. Cuoco, and J. W. A. Robinson, Challenges in identifying chiral spin textures via the topological Hall effect, Commun. Mater. **3**, 19 (2022).

[8] H. Y. Hwang, Y. Iwasa, M. Kawasaki, B. Keimer, N. Nagaosa, and Y. Tokura, Emergent phenomena at oxide interfaces, Nat. Mater. **11**, 103 (2012).

[9] P. Zubko, S. Gariglio, M. Gabay, P. Ghosez, and J.-M. Triscone, Interface physics in complex oxide heterostructures, Annu. Rev. Condens. Matter Phys. **2**, 141 (2011).

[10] H. Guo, Z. Wang, S. Dong, S. Ghosh, M. Saghayezhian, L. Chen, Y. Weng, A. Herklotz, T. Z. Ward, R. Jin, S. T. Pantelides, Y. Zhu, J. Zhang, and E. W. Plummer, Interface-induced multiferroism by design in complex oxide superlattices, Proc. Natl. Acad. Sci. U.S.A. **114**, E5062 (2017).

[11] M. Meng, Z. Wang, A. Fathima, S. Ghosh, M. Saghayezhian, J. Taylor, R. Jin, Y. Zhu, S. T. Pantelides, J. Zhang, E. W. Plummer, and H. Guo, Interface-induced magnetic polar metal phase in complex oxides, Nat. Commun. **10**, 5248 (2019).

[12] H. Guo, M. Saghayezhian, Z. Wang, Y. Zhu, J. Zhang, and W. Plummer, Visualizing quantum phenomena at complex oxide interfaces: An atomic view from scanning transmission electron microscopy, Front. Phys. **15**, 13401 (2020).

[13] J. Matsuno, N. Ogawa, K. Yasuda, F. Kagawa, W. Koshibae, N. Nagaosa, Y. Tokura, and M. Kawasaki, Interface-driven topological Hall effect in $SrRuO_3$-$SrIrO_3$ bilayer, Sci. Adv. **2**, e1600304 (2016).

[14] B. Pang, L. Zhang, Y. B. Chen, J. Zhou, S. Yao, S. Zhang, and Y. Chen, Spin-glass-like behavior and topological Hall effect in $SrRuO_3$/$SrIrO_3$ superlattices for oxide spintronics applications, ACS Appl. Mater. Interfaces **9**, 3201 (2017).

[15] Y. Ohuchi, J. Matsuno, N. Ogawa, Y. Kozuka, M. Uchida, Y. Tokura, and M. Kawasaki, Electric-field control of anomalous and topological Hall effects in oxide bilayer thin films, Nat. Commun. **9**, 213 (2018).

[16] L. Vistoli, W. Wang, A. Sander, Q. Zhu, B. Casals, R. Cichelero, A. Barthélémy, S. Fusil, G. Herranz, S. Valencia, R. Abrudan, E. Weschke, K. Nakazawa, H. Kohno, J. Santamaria, W. Wu, V. Garcia, and M. Bibes, Giant topological Hall effect in correlated oxide thin films, Nat. Phys. **15**, 67 (2019).

[17] Q. Qin, L. Liu, W. Lin, X. Shu, Q. Xie, Z. Lim, C. Li, S. He, G. M. Chow, and J. Chen, Emergence of topological Hall effect in a $SrRuO_3$ single layer, Adv. Mater. **31**, 1807008 (2019).

[18] E. Skoropata, J. Nichols, J. M. Ok, R. V. Chopdekar, E. S. Choi, A. Rastogi, C. Sohn, X. Gao, S. Yoon, T. Farmer, R. D. Desautels, Y. Choi, D. Haskel, J. W. Freeland, S. Okamoto, M. Brahlek, and H. N. Lee, Interfacial tuning of chiral magnetic interactions for large topological Hall effects in $LaMnO_3$/$SrIrO_3$ heterostructures, Sci. Adv. **6**, eaaz3902 (2020).

[19] Y. Gu, Y.-W. Wei, K. Xu, H. Zhang, F. Wang, F. Li, M. S. Saleem, C.-Z. Chang, J. Sun, C. Song, J. Feng, X. Zhong, W. Liu, Z. Zhang, J. Zhu, and F. Pan, Interfacial oxygen-octahedral-tilting-driven electrically tunable topological Hall effect in ultrathin $SrRuO_3$ films, J. Phys. D: Appl. Phys. **52**, 404001 (2019).

[20] L. Wang, Q. Feng, Y. Kim, R. Kim, K. H. Lee, S. D. Pollard, Y. J. Shin, H. Zhou, W. Peng, D. Lee, W. Meng, H. Yang, J. H. Han, M. Kim, Q. Lu, and T. W. Noh, Ferroelectrically tunable magnetic skyrmions in ultrathin oxide heterostructures, Nat. Mater. **17**, 1087 (2018).

[21] K.-Y. Meng, A. S. Ahmed, M. Baćani, A.-O. Mandru, X. Zhao, N. Bagués, B. D. Esser, J. Flores, D. W. McComb, H. J. Hug, and F. Yang, Observation of nanoscale skyrmions in $SrIrO_3$/$SrRuO_3$ bilayers, Nano Lett. **19**, 3169 (2019).

[22] H. Huang, S.-J. Lee, B. Kim, B. Sohn, C. Kim, C.-C. Kao, and J.-S. Lee, Detection of the chiral spin structure in ferromagnetic $SrRuO_3$ thin film, ACS Appl. Mater. Interfaces **12**, 37757 (2020).

[23] P. Zhang, A. Das, E. Barts, M. Azhar, L. Si, K. Held, M. Mostovoy, and T. Banerjee, Robust skyrmion-bubble textures in $SrRuO_3$ thin films stabilized by magnetic anisotropy, Phys. Rev. Research **2**, 032026(R) (2020).

[24] B. Sohn, B. Kim, S. Y. Park, H. Y. Choi, J. Y. Moon, T. Choi, Y. J. Choi, H. Zhou, J. W. Choi, A. Bombardi, D. G. Porter, S. H. Chang, J. H. Han, and C. Kim, Stable humplike Hall effect and noncoplanar spin textures in $SrRuO_3$ ultrathin films, Phys. Rev. Research **3**, 023232 (2021).

[25] S. D. Seddon, D. E. Dogaru, S. J. R. Holt, D. Rusu, J. J. P. Peters, A. M. Sanchez, and M. Alexe, Real-space observation of ferroelectrically induced magnetic spin crystal in $SrRuO_3$, Nat. Commun. **12**, 2007 (2021).

[26] N. Mohanta, E. Dagotto, and S. Okamoto, Topological Hall effect and emergent skyrmion crystal at manganite-iridate oxide interfaces, Phys. Rev. B **100**, 064429 (2019).

[27] N. Nagaosa, J. Sinova, S. Onoda, A. H. MacDonald, and N. P. Ong, Anomalous Hall effect, Rev. Mod. Phys. **82**, 1539 (2010).

[28] G. Koster, L. Klein, W. Siemons, G. Rijnders, J. S. Dodge, C.-B. Eom, D. H. A. Blank, and M. R. Beasley, Structure, physical properties, and applications of $SrRuO_3$ thin films, Rev. Mod. Phys. **84**, 253 (2012).

[29] Z. Fang, N. Nagaosa, K. S. Takahashi, A. Asamitsu, R. Mathieu, T. Ogasawara, H. Yamada, M. Kawasaki, Y. Tokura, and K. Terakura, The anomalous Hall effect and magnetic monopoles in momentum space, Science **302**, 92 (2003).

[30] L. Wang, Q. Feng, H. G. Lee, E. K. Ko, Q. Lu, and T. W. Noh, Controllable thickness inhomogeneity and Berry curvature engineering of anomalous Hall effect in $SrRuO_3$ ultrathin films, Nano Lett. **20**, 2468 (2020).

[31] D. Tian, Z. Liu, S. Shen, Z. Li, Y. Zhou, H. Liu, H. Chen, and P. Yu, Manipulating Berry curvature of $SrRuO_3$ thin films via epitaxial strain, Proc. Natl. Acad. Sci. U.S.A. **118**, e2101946118 (2021).

[32] D. J. Groenendijk, C. Autieri, T. C. van Thiel, W. Brzezicki, J. R. Hortensius, D. Afanasiev, N. Gauquelin, P. Barone, K. H. W. van den Bos, S. van Aert, J. Verbeeck, A. Filippetti, S. Picozzi, M. Cuoco, and A. D. Caviglia, Berry phase engineering at oxide interfaces, Phys. Rev. Research **2**, 023404 (2020).

[33] H. Han, H. Zhou, C. Guillemard, M. Valvidares, A. Sharma, Y. Li, A. K. Sharma, I. Kostanovskiy, A. Ernst, and S. S. P. Parkin, Reversal of anomalous Hall effect and octahedral tilting in $SrRuO_3$ thin films via hydrogen spillover, Adv. Mater. **35**, 2207246 (2023).

[34] D. Kan, T. Moriyama, K. Kobayashi, and Y. Shimakawa, Alternative to the topological interpretation of the transverse resistivity anomalies in $SrRuO_3$, Phys. Rev. B **98**, 180408(R) (2018).

[35] D. Kan, T. Moriyama, and Y. Shimakawa, Field-sweep-rate and time dependence of transverse resistivity anomalies in ultrathin $SrRuO_3$ films, Phys. Rev. B **101**, 014448 (2020).

[36] G. Kimbell, P. M. Sass, B. Woltjes, E. K. Ko, T. W. Noh, W. Wu, and J. W. A. Robinson, Two-channel anomalous Hall effect in $SrRuO_3$, Phys. Rev. Mater. **4**, 054414 (2020).

[37] L. Wysocki, L. Yang, F. Gunkel, R. Dittmann, P. H. M. van Loosdrecht, and I. Lindfors-Vrejoiu, Validity of magnetotransport detection of skyrmions in epitaxial $SrRuO_3$ heterostructures, Phys. Rev. Mater. **4**, 054402 (2020).

[38] G. Kim, K. Son, Y. E. Suyolcu, L. Miao, N. J. Schreiber, H. P. Nair, D. Putzky, M. Minola, G. Christiani, P. A. van Aken, K. M. Shen, D. G. Schlom, G. Logvenov, and B. Keimer, Inhomogeneous ferromagnetism mimics signatures of the topological Hall effect in $SrRuO_3$ films, Phys. Rev. Mater. **4**, 104410 (2020).

[39] L. Yang, L. Wysocki, J. Schöpf, L. Jin, A. Kovács, F. Gunkel, R. Dittmann, P. H. M. van Loosdrecht, and I. Lindfors-Vrejoiu, Origin of the hump anomalies in the Hall resistance loops of ultrathin $SrRuO_3/SrIrO_3$ multilayers, Phys. Rev. Mater. **5**, 014403 (2021).

[40] L. Miao, N. J. Schreiber, H. P. Nair, B. H. Goodge, S. Jiang, J. P. Ruf, Y. Lee, M. Fu, B. Tsang, Y. Li, C. Zeledon, J. Shan, K. F. Mak, L. F. Kourkoutis, D. G. Schlom, and K. M. Shen, Strain relaxation induced transverse resistivity anomalies in $SrRuO_3$ thin films, Phys. Rev. B **102**, 064406 (2020).

[41] B. Sohn, B. Kim, J. W. Choi, S. H. Chang, J. H. Han, and C. Kim, Hump-like structure in Hall signal from ultra-thin $SrRuO_3$ films without inhomogeneous anomalous Hall effect, Curr. Appl. Phys. **20**, 186 (2020).

[42] P. Roy, A. Carr, T. Zhou, B. Paudel, X. Wang, D. Chen, K. T. Kang, A. Pateras, Z. Corey, S. Lin, J.-X. Zhu, M. V. Holt, J. Yoo, V. Zapf, H. Zeng, F. Ronning, Q. Jia, and A. Chen, Origin of topological Hall-like feature in epitaxial $SrRuO_3$ thin films, Adv. Electron. Mater. **9**, 2300020 (2023).

[43] C. Yan, Z. Tao, Z. Gao, Z. Li, X. Xiao, H. Wang, L. Chen, and R. Liu, Topological Hall-like magnetoresistance humps in anomalous Hall loops caused by planar Hall effect, Phys. Rev. B **108**, 094414 (2023).

[44] C. Ard, E. Camrud, O. Pinaud, and H. Chen, Bounds and anomalies of inhomogeneous anomalous Hall effects, Commun. Phys. **8**, 209 (2025).

[45] L. Tai, B. Dai, J. Li, H. Huang, S. K. Chong, K. L. Wong, H. Zhang, P. Zhang, P. Deng, C. Eckberg, G. Qiu, H. He, D. Wu, S. Xu, A. Davydov, R. Wu, and K. L. Wang, Distinguishing the two-component anomalous Hall effect from the topological Hall effect, ACS Nano **16**, 17336 (2022).

[46] P. Padhan, W. Prellier, and R. C. Budhani, Antiferromagnetic coupling and enhanced magnetization in all-ferromagnetic superlattices, Appl. Phys. Lett. **88**, 192509 (2006).

[47] J. W. Seo, W. Prellier, P. Padhan, P. Boullay, J.-Y. Kim, H. Lee, C. D. Batista, I. Martin, E. E. M. Chia, T. Wu, B.-G. Cho, and C. Panagopoulos, Tunable magnetic interaction at the atomic scale in oxide heterostructures, Phys. Rev. Lett. **105**, 167206 (2010).

[48] M. Ziese, I. Vrejoiu, E. Pippel, P. Esquinazi, D. Hesse, C. Etz, J. Henk, A. Ernst, I. V. Maznichenko, W. Hergert, and I. Mertig, Tailoring magnetic interlayer coupling in $La_{0.7}Sr_{0.3}MnO_3/SrRuO_3$ superlattices, Phys. Rev. Lett. **104**, 167203 (2010).

[49] M. Ziese, I. Vrejoiu, E. Pippel, E. Nikulina, and D. Hesse, Magnetic properties of $Pr_{0.7}Ca_{0.3}MnO_3/SrRuO_3$ superlattices, Appl. Phys. Lett. **98**, 132504 (2011).

[50] M. Ziese, E. Pippel, E. Nikulina, M. Arredondo, and I. Vrejoiu, Exchange coupling and exchange bias in $La_{0.7}Sr_{0.3}MnO_3$-$SrRuO_3$ superlattices, Nanotechnology **22**, 254025 (2011).

[51] S. Das, A. D. Rata, I. V. Maznichenko, S. Agrestini, E. Pippel, N. Gauquelin, J. Verbeeck, K. Chen, S. M. Valvidares, H. Babu Vasili, J. Herrero-Martin, E. Pellegrin, K. Nenkov, A. Herklotz, A. Ernst, I. Mertig, Z. Hu, and K. Dörr, Low-field switching of noncollinear spin texture at $La_{0.7}Sr_{0.3}MnO_3$-$SrRuO_3$ interfaces, Phys. Rev. B **99**, 024416 (2019).

[52] M. Saghayezhian, S. Kouser, Z. Wang, H. Guo, R. Jin, J. Zhang, Y. Zhu, S. T. Pantelides, and E. W. Plummer, Atomic-scale determination of spontaneous magnetic reversal in oxide heterostructures, Proc. Natl. Acad. Sci. U.S.A. **116**, 10309 (2019).

[53] Z. Liao, F. Li, P. Gao, L. Li, J. Guo, X. Pan, R. Jin, E. W. Plummer, and J. Zhang, Origin of the metal-insulator transition in ultrathin films of $La_{2/3}Sr_{1/3}MnO_3$, Phys. Rev. B **92**, 125123 (2015).

[54] Z. Liao, R. Jin, E. W. Plummer, and J. Zhang, Delicate competing electronic states in ultrathin manganite films, Phys. Rev. B **95**, 085130 (2017).

[55] L. Chen, Z. Wang, G. Wang, H. Guo, M. Saghayezhian, Z. Liao, Y. Zhu, E. W. Plummer, and J. Zhang, Surface and interface properties of $La_{2/3}Sr_{1/3}MnO_3$ thin films on $SrTiO_3$ (001), Phys. Rev. Mater. **3**, 044407 (2019).

[56] D. Howe, Z. Wang, M. Saghayezhian, Z. Ali, P. Siwakoti, H. Ling, Y. Liang, E. W. Plummer, Y. Zhu, and J. Zhang, Buffer-layer effect on the ferromagnetism of manganite heterojunctions, Phys. Rev. Mater. **9**, 044409 (2025).

[57] H. Ling, X. Du, Z. Deng, K. Hu, Q. Sui, Z. Fan, L. Kong, D. Li, S. Tai, W. Li, Y. Liang, P. Chen, K. Liu, Z. Liao, M. Meng, X. Liu, Z. Wang, and J. Zhang, Manifestation of asymmetric manganite-ruthenate interfaces, Phys. Rev. B **114**, 034409 (2026).

[58] See Supplemental Material at [URL will be inserted by publisher] for film growth and thickness calibration, structural and chemical characterization, longitudinal transport, thickness- and stacking-dependent Hall measurements, magnetic anisotropy data, and the derivation connecting scalar spin chirality to the emergent magnetic flux and topological Hall response; which includes Ref. [65].

[59] T. Moriya, New mechanism of anisotropic superexchange interaction, Phys. Rev. Lett. **4**, 228 (1960).

[60] A. Fert, N. Reyren, and V. Cros, Magnetic skyrmions: Advances in physics and potential applications, Nat. Rev. Mater. **2**, 17031 (2017).

[61] M. Saghayezhian, Z. Wang, H. Guo, R. Jin, Y. Zhu, J. Zhang, and E. W. Plummer, Exchange bias and inverted hysteresis in monolithic oxide films by structural gradient, Phys. Rev. Research **1**, 033160 (2019).

[62] B. Berg and M. Lüscher, Definition and statistical distributions of a topological number in the lattice O(3) σ-model, Nucl. Phys. B **190**, 412 (1981).

[63] K. Ohgushi, S. Murakami, and N. Nagaosa, Spin anisotropy and quantum Hall effect in the kagomé lattice: Chiral spin state based on a ferromagnet, Phys. Rev. B **62**, R6065(R) (2000).

[64] A. Neubauer, C. Pfleiderer, B. Binz, A. Rosch, R. Ritz, P. G. Niklowitz, and P. Böni, Topological Hall effect in the A phase of MnSi, Phys. Rev. Lett. **102**, 186602 (2009).

[65] R. S. Mrinaleni, E. P. Amaladass, A. T. Sathyanarayana, P. Jegadeesan, R. Pandian, S. Amirthapandian, P. Gupta, S. K. Rai, and A. Mani, Topological Hall-like anomalies from twisted magnetic exchange spring in $Nd_{0.6}Sr_{0.4}MnO_3/SrRuO_3$ heterostructures, arXiv:2408.03162.

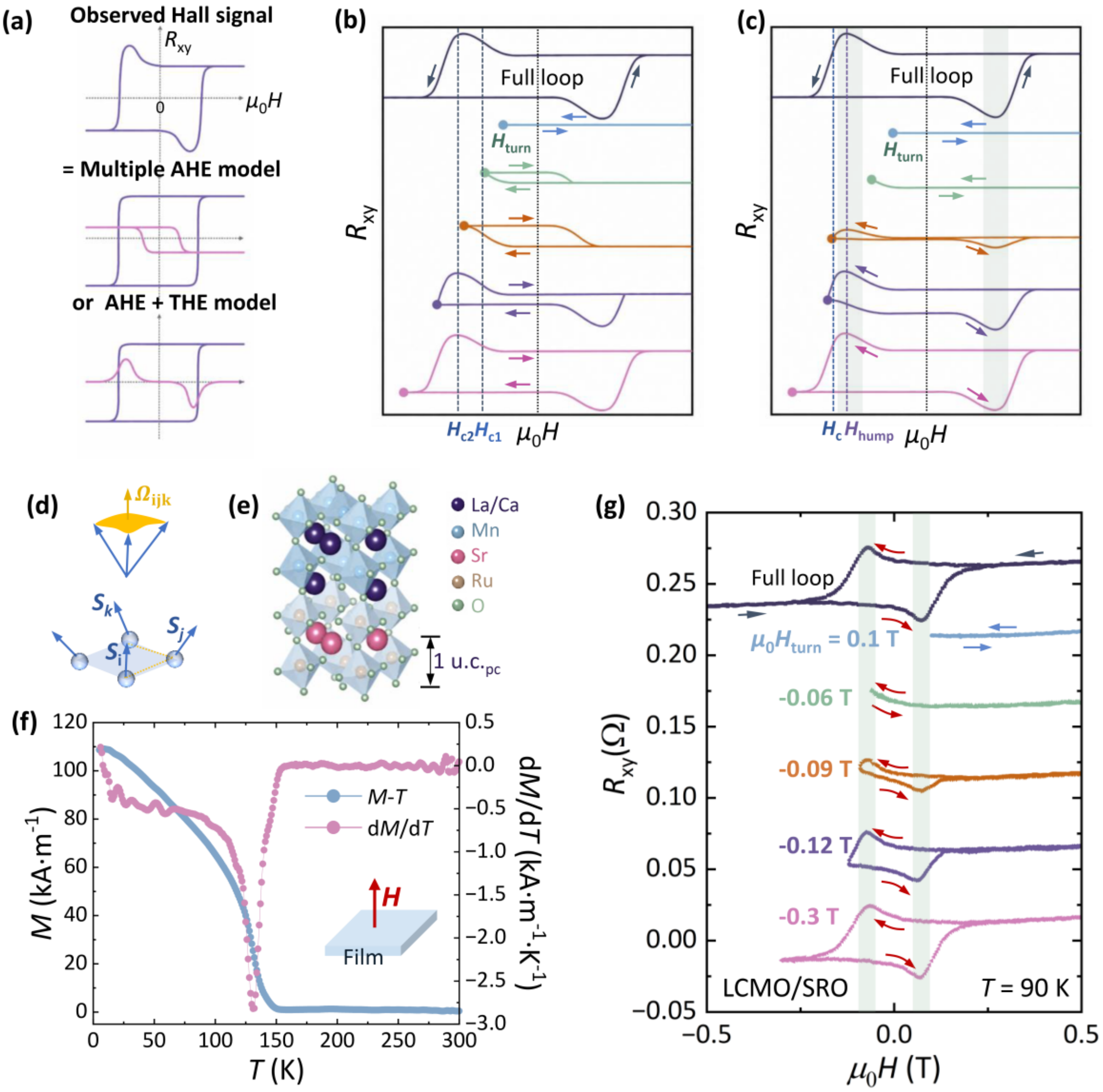

**FIG. 1. Anomalous Hall effect from interfacial noncoplanar magnetic structure.** **(a)** Schematic multiple-AHE and AHE+THE interpretations of the Hall anomaly; blue and magenta denote the two AHE contributions. **(b, c)** Schematic minor loop behaviors with different turning fields ($\mu_0H_{\text{turn}}$ denoted by the left end dots) for the multiple-AHE and AHE+THE models, respectively. Vertical dashed lines indicate the characteristic fields. **(d)** Illustrated noncoplanar spin structure on a square plaquette (bottom) and a triad of spins subtending a solid angle $\Omega_{\text{ijk}}$ with finite local scalar chirality. **(e)** Ball model of the LCMO/SRO interface. A scale bar corresponding to one pseudocubic unit cell (~3.902 Å) is marked. **(f)** Temperature-dependent magnetization $M$ and $\frac{\mathrm{d}M}{\mathrm{d}T}$ and **(g)** full and minor Hall loops at $T$ = 90 K for different $\mu_0H_{\text{turn}}$ values of LCMO(8 u.c.)/SRO(40 u.c.), respectively. Successive traces are shifted upward by $0.05\ \Omega$ with the same offset applied to both branches. Arrows indicate sweep directions in **(b), (c),** and **(g)**; shading areas highlight the hump regions in **(c)** and **(g)**.

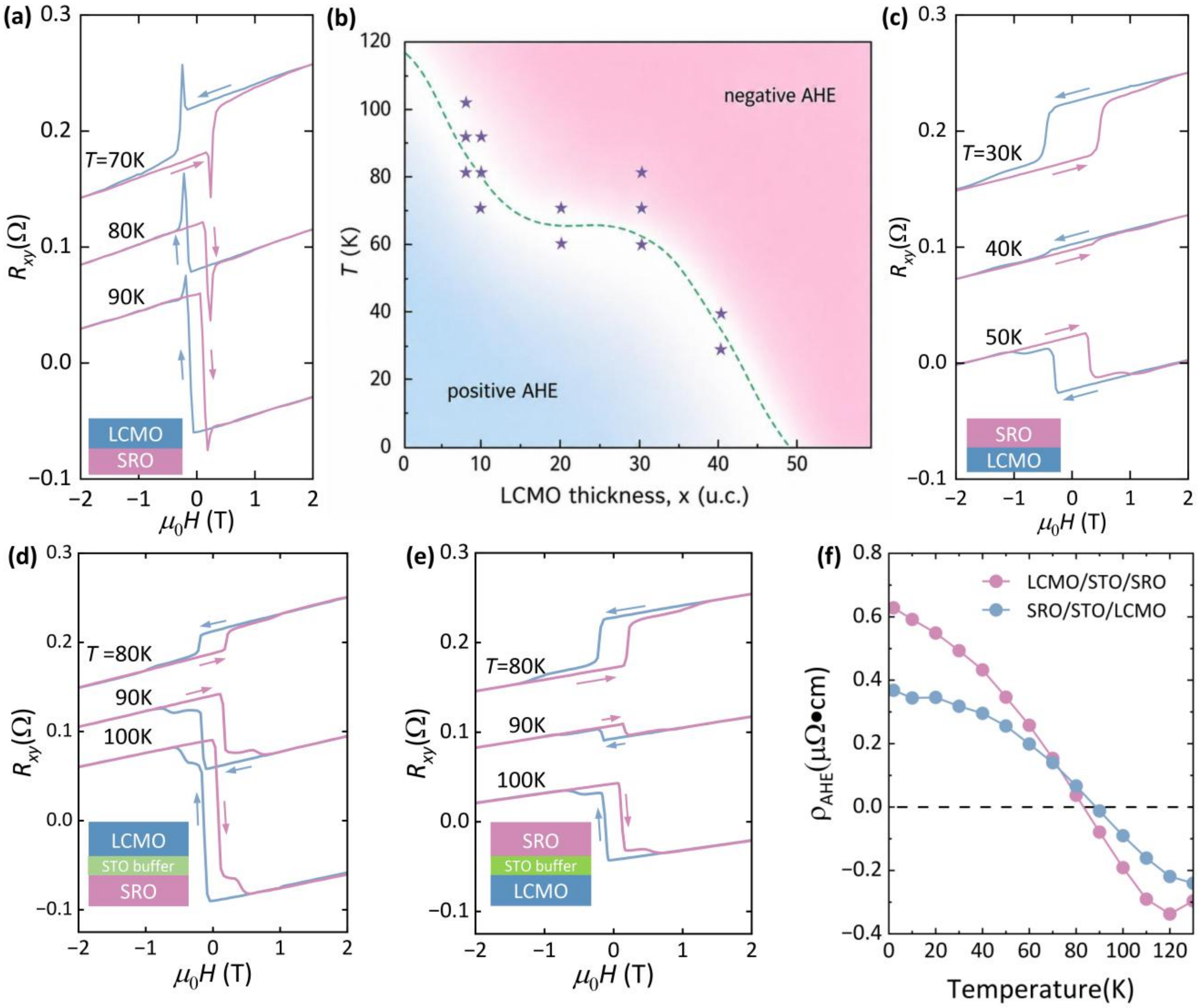

**FIG. 2. Thickness, temperature, stacking-order, and spacer dependence of the THE-like Hall response.** **(a)** Hall resistance $R_{xy}(\mu_0H)$ of LCMO(10 u.c.)/SRO(40 u.c.) at the indicated temperatures. Successive curves are vertically offset by 0.1 Ω; arrows indicate sweep directions. **(b)** Temperature–LCMO-thickness phase diagram. Blue and pink backgrounds schematically denote positive and negative AHE, respectively; darker shading indicates qualitatively larger absolute amplitudes. The green dashed line marks the AHE sign-reversal boundary, and purple stars mark measured points with distinct THE-like signals. **(c)** Hall resistance $R_{xy}(\mu_0H)$ of the reversed SRO(40 u.c.)/LCMO(10 u.c.) across its AHE sign reversal. **(d), (e)** Hall loops of LCMO(10 u.c.)/STO(3 u.c.)/SRO(40 u.c.) and SRO(40 u.c.)/STO(3 u.c.)/LCMO(10 u.c.), respectively; insets: stacking schematics. **(f)** Temperature dependence of the extracted saturated anomalous Hall resistivity for both stacking sequences.

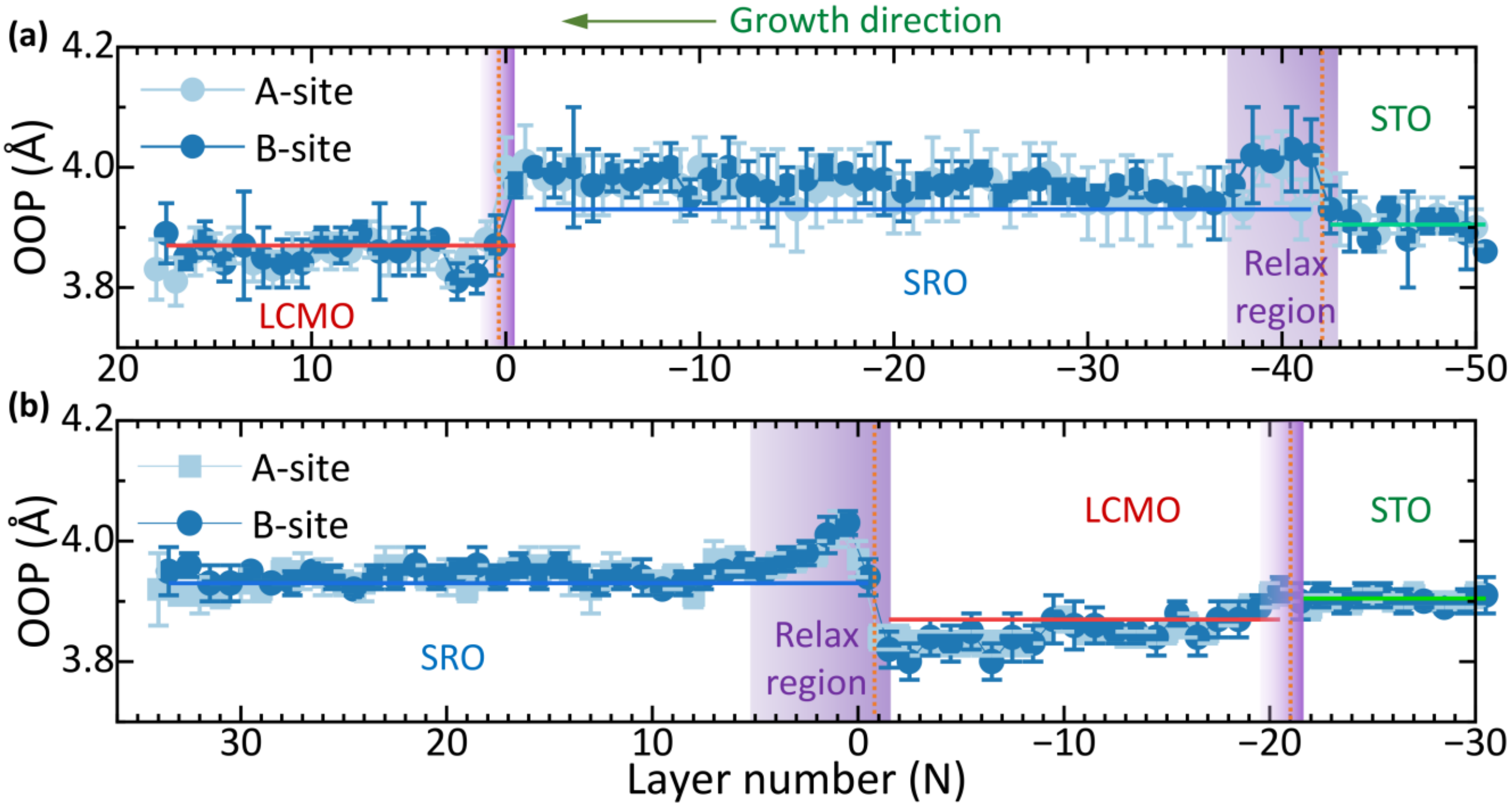

**FIG. 3. Asymmetric interfacial structure in LCMO/SRO and SRO/LCMO.** Layer-resolved out-of-plane lattice spacings from A-site (light blue) and B-site (dark blue) columns in **(a)** LCMO(20 u.c.)/SRO(40 u.c.) and **(b)** SRO(40 u.c.)/LCMO(20 u.c.), respectively. The data was obtained from the average of 5 different areas with totally imaging range of ~200 nm along the interface. Red, blue, and green solid lines mark the corresponding bulk pseudocubic c-axis parameters of LCMO, SRO, and STO. Orange dotted lines indicate the interfaces; purple shading areas highlight structural relaxation regions. Layer 0 denotes the first interfacial (La,Ca)O layer.

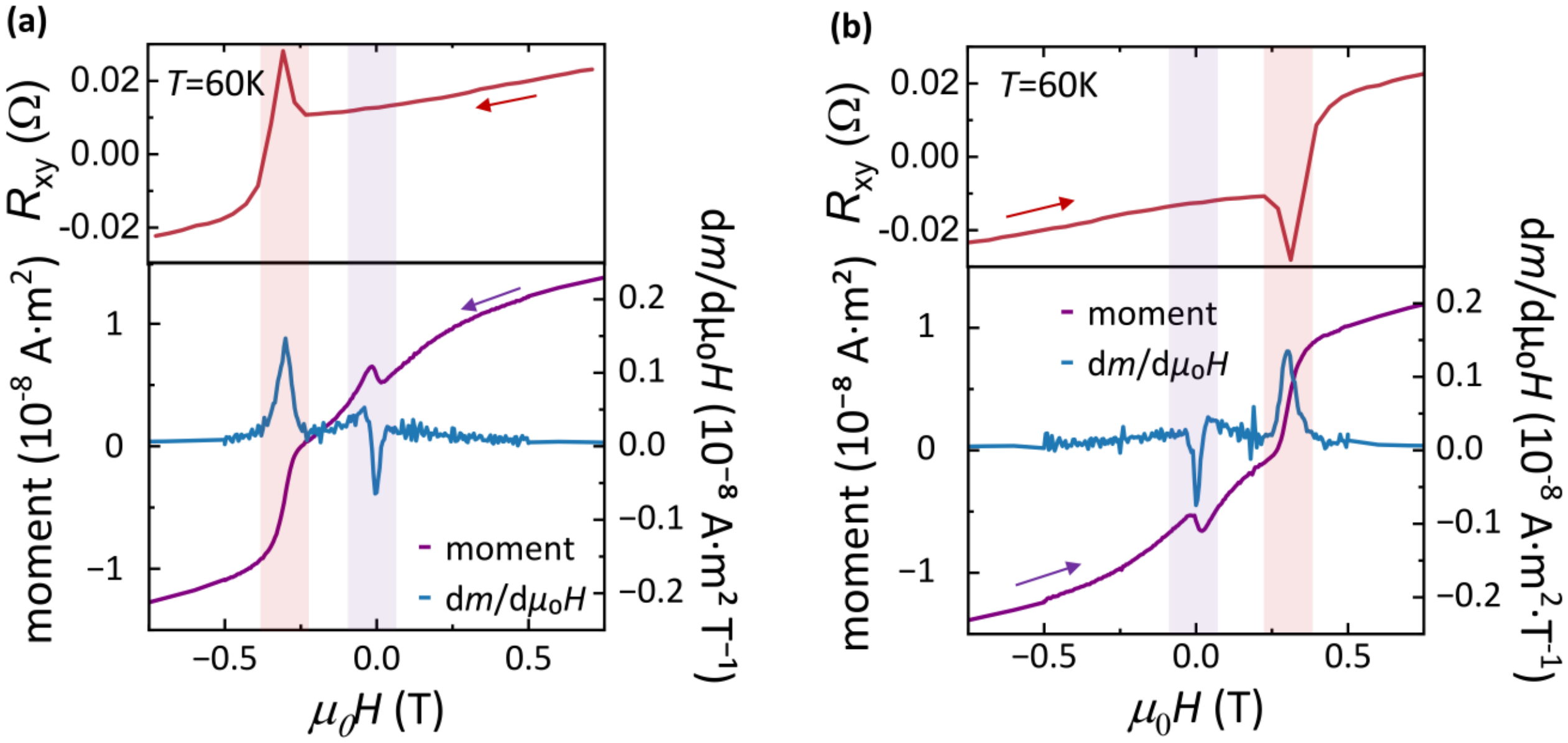

**FIG. 4. Magnetic property along with the THE-like Hall response in LCMO/SRO. (a)** positive to negative and **(b)** negative to positive field sweep of $R_{xy}$, effective magnetic moment $m(\mu_0 H)$ and its derivative $\mathrm{d}m/\mathrm{d}(\mu_0 H)$ for LCMO(20 u.c.)/SRO(40 u.c.) at 60 K. Arrows indicate sweep directions. Red and purple shading highlights the field window for $\mathrm{d}m/\mathrm{d}(\mu_0 H)$ peak along with Hall extrema and low-field exchange-spring-like feature in m(H), respectively.

# Supplemental Material

## Exchange Coupling Stabilizes Interfacial Spin Chirality in Manganite–Ruthenate Heterostructures

Haoming Ling[1,3], Zhixiong Deng[2], Enling Wang[1,3], Kai Hu[1], Qiangtao Sui[1], Zixin Fan[1,3], Feng Ran[1,3], Yi Jiang[1,3], Lingyuan Kong[1], Dingyi Li[1,3], Shaojie Tai[1,3], Yan Liang[1], Pan Chen[1], Zhaoliang Liao[2], Zhen Wang[2], and Jiandi Zhang[1,3*]

[1] *Beijing National Laboratory for Condensed Matter Physics, Institute of Physics, Chinese Academy of Sciences, Beijing 100190, China*

[2] *School of National Synchrotron Radiation Laboratory, University of Science and Technology of China, Hefei 230026, China*

[3] *College of Physics, University of Chinese Academy of Sciences, Beijing 100190, China*

*Corresponding author: jiandiz@iphy.ac.cn

This Supplemental Material presents the growth and characterization methods, supporting transport and magnetic measurements, and the addition information about the THE-like response. Sections I–IV accompany Figs. S1–S8; Sec. V develops the relation between noncoplanar spins and the Hall response, and Sec. VI discusses the finite temperature window. Reference numbers follow those of the main text.

## I. Film growth and thickness control

Epitaxial $La_{0.78}Ca_{0.22}MnO_3/SrRuO_3$ (LCMO/SRO) and reversed SRO/LCMO heterostructures were grown on $TiO_2$-terminated $SrTiO_3$ (STO) (001) substrates by pulsed-laser deposition. The layer sequence is written from the top layer toward the substrate; thicknesses are given in pseudocubic unit cells (u.c.). In the principal thickness series, the SRO layer is fixed at 40 u.c. and $x$ denotes the LCMO thickness. LCMO supplies predominantly in-plane (IP) Mn moments, whereas SRO has a predominantly out-of-plane (OOP) magnetic anisotropy, as discussed in the main text [46–57].

A KrF excimer laser (248 nm) was operated at a fluence of approximately 2 J $cm^{-2}$ and a repetition rate of 3 Hz. The chamber base pressure was $5 \times 10^{-9}$ mbar, and the substrate temperature was maintained near 665 °C. SRO was deposited under approximately 0.1 mbar oxygen containing about 1% ozone; LCMO was deposited under 0.15 mbar oxygen containing 4–5% ozone. After growth, the samples were cooled to room temperature in an oxidizing atmosphere at a controlled rate.

Reflection high-energy electron diffraction (RHEED) monitored the growth in situ. Figure S1(a) shows the specular intensity during deposition of a 40-u.c. SRO layer. Figure S1(b) compares LCMO layers of 5, 10, and 20 u.c. grown on identically prepared SRO underlayers. Substrate preparation, laser conditions, temperature, and oxidizing atmosphere were kept unchanged while the LCMO deposition duration was varied. The sustained oscillations support unit-cell-level thickness control under comparable growth conditions.

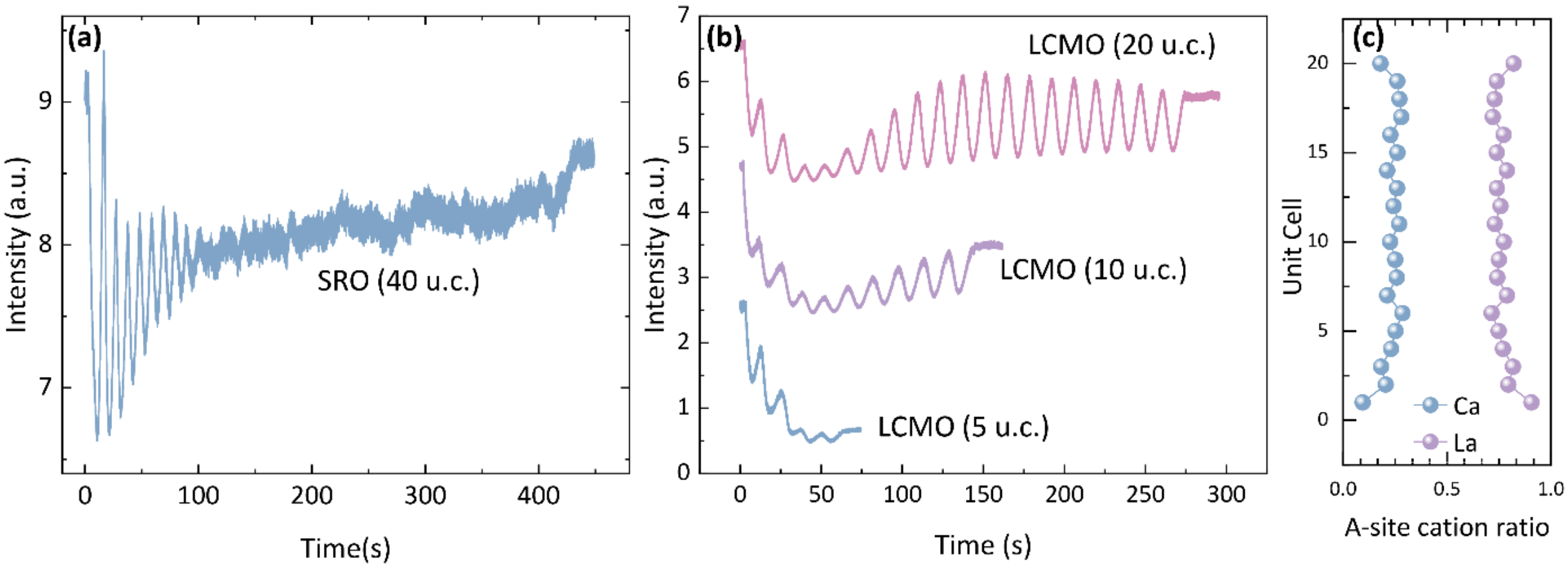

**FIG. S1. Film growth and A-site composition in LCMO/SRO. (a)** Specular RHEED intensity during growth of SRO(40 u.c.). **(b)** RHEED oscillations during growth of LCMO layers with thicknesses of 5, 10, and 20 u.c. on SRO(40 u.c.). Successive traces are vertically offset for clarity. **(c)** Layer-resolved Ca and La fractions from STEM-EDS of LCMO(20 u.c.); blue and purple denote Ca and La, respectively. The average Ca/(Ca + La) ratio is approximately 0.22.

The A-site composition was examined by scanning transmission electron microscopy with energy-dispersive x-ray spectroscopy (STEM-EDS). The layer-resolved Ca and La fractions in Fig. S1(c) give an approximately uniform Ca/(Ca + La) ratio of 0.22 within the analyzed 20-u.c. LCMO layer, consistent with the nominal composition.

## II. Interface structure and chemical characterization

Cross-sectional specimens were prepared by focused-ion-beam milling using $Ga^{+}$ ions. High-angle annular dark-field scanning transmission electron microscopy (HAADF-STEM) was performed on a double-aberration-corrected JEOL GrandARM microscope operated at 300 kV and equipped with a Gatan K3 direct electron detector. The HAADF collection angles were 68–280 mrad. Atomic-column positions were obtained by two-dimensional Gaussian fitting of the intensity distributions. OOP lattice spacings were extracted independently from the A-site and B-site columns.

Figure S2 shows the atomic-resolution images used for the structural comparison in Fig. 3 of the main text. The profiles in Fig. 3 average measurements from five regions with a combined lateral extent of approximately 200 nm along the interface. For LCMO grown on SRO, the principal spacing change at the functional interface is confined to one to two u.c., whereas a broader relaxation occurs near the underlying SRO/STO boundary. For SRO grown on LCMO, the spacing evolves more gradually over several u.c. on the SRO side. Both structural datasets were obtained from heterostructures with 20-u.c. LCMO layers and establish a stacking-dependent interfacial motif rather than a separate structural determination at every transport thickness.

Electron energy-loss spectroscopy (EELS) was performed with an approximately 0.7-Å probe, a convergence semi-angle of 11 mrad, and a collection semi-angle of 100 mrad. Spectrum images were acquired across the interfaces with a nominal step size of 0.08 Å and a dwell time of 1 ms per pixel. Power-law background subtraction and Fourier-log deconvolution were applied to reduce background and multiple-scattering contributions. Sr, Ru, La, Ca, and Mn maps were constructed under identical acquisition and processing conditions.

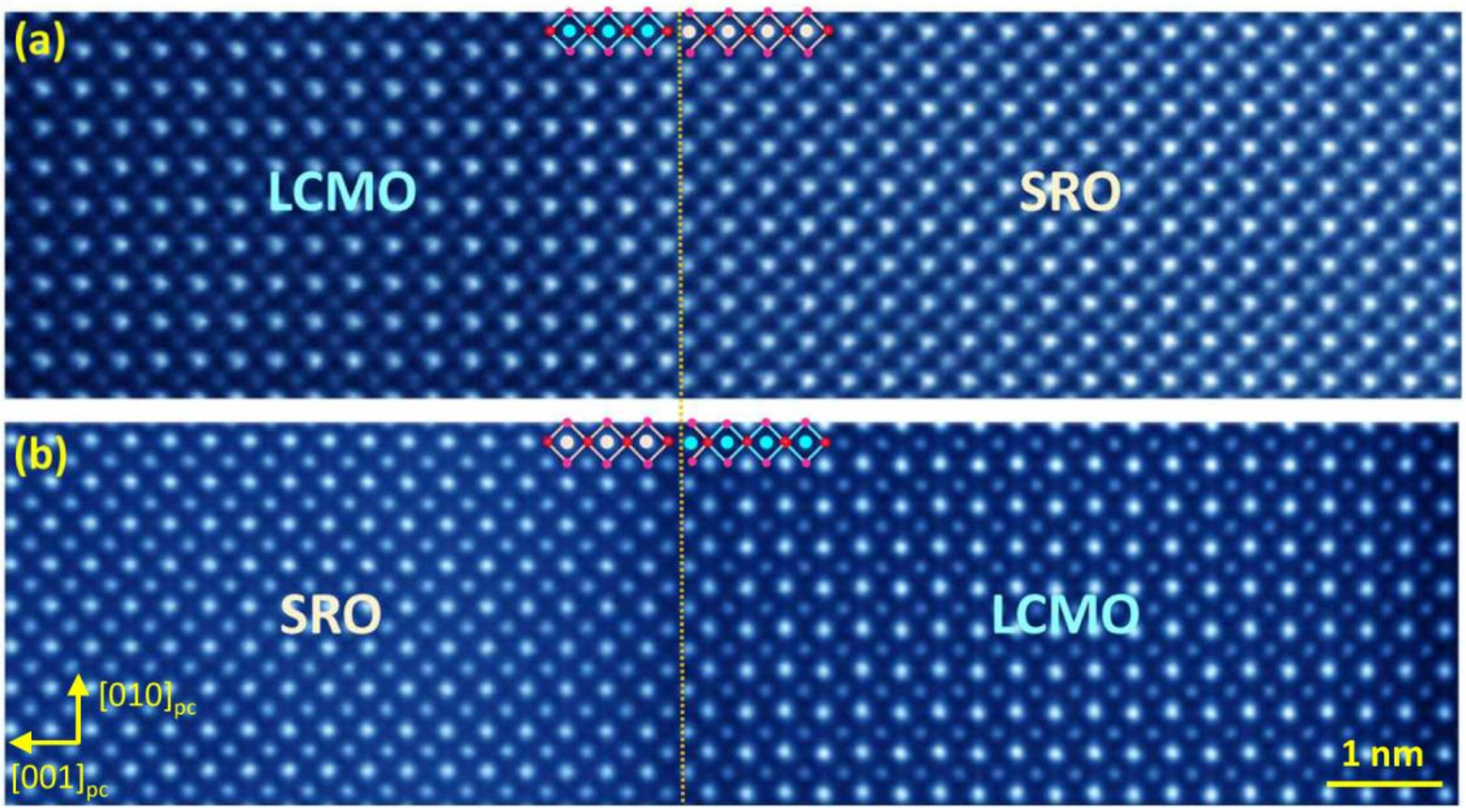

**FIG. S2. Atomic-resolution interfacial structure in LCMO/SRO and SRO/LCMO. (a)**, **(b)** HAADF-STEM images of LCMO(20 u.c.)/SRO(40 u.c.) and SRO(40 u.c.)/LCMO(20 u.c.), respectively, corresponding to the lattice-spacing profiles in Fig. 3 of the main text. Yellow dotted lines indicate the interfaces. Overlaid $BO_6$ cross sections illustrate the local octahedral framework. Yellow arrows indicate pseudocubic directions. The 1-nm scale bar in (b) applies to both panels.

The HAADF-STEM images and elemental maps in Fig. S3 confirm the intended layer sequence and distinguish the two chemical interface configurations. The interfaces are consistent with $MnO_2$–(La,Ca)O–$RuO_2$ for LCMO/SRO and $RuO_2$–SrO–$MnO_2$ for SRO/LCMO. The imaged regions show limited intermixing without a secondary phase extending through the films. Reversing the stacking sequence therefore changes the local bonding and chemical termination together with the structural relaxation profile.

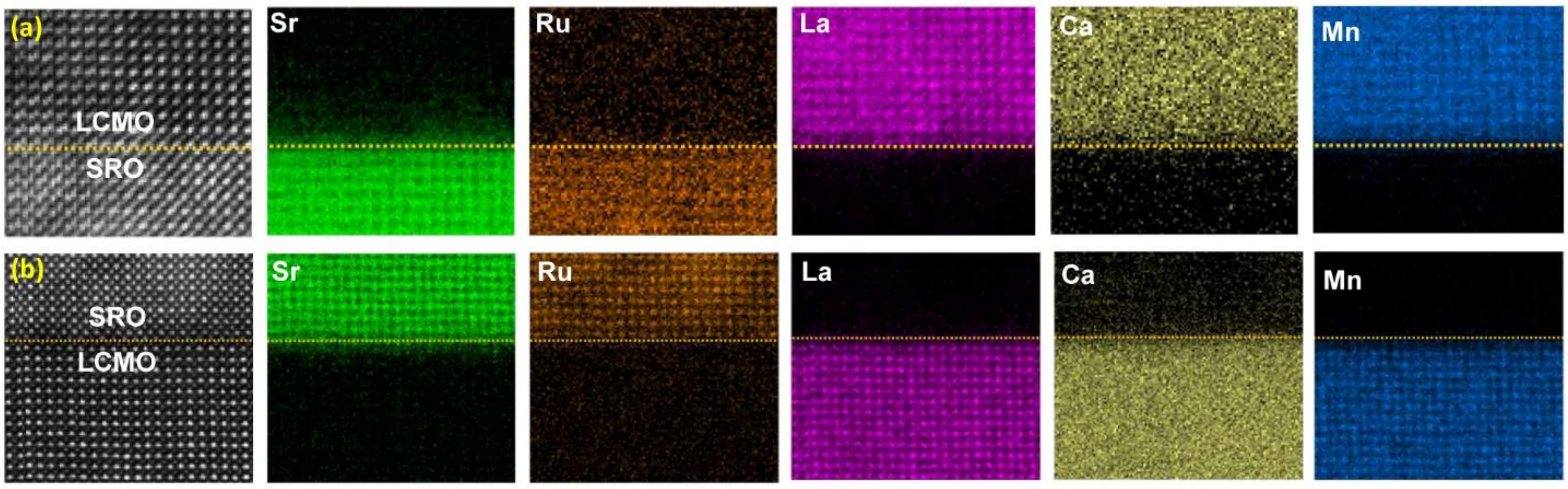

**FIG. S3. Elemental maps of the LCMO/SRO and SRO/LCMO interfaces.** HAADF-STEM images and corresponding EELS elemental maps of Sr, Ru, La, Ca, and Mn in **(a)** LCMO(20 u.c.)/SRO(40 u.c.) and **(b)** SRO(40 u.c.)/LCMO(20 u.c.), respectively. Yellow dotted lines indicate the interfaces.

Figure S4 compares Mn $L_{2,3}$-edge and O K-edge spectra averaged over comparable LCMO regions. No detectable rigid energy shift is resolved within the experimental resolution. The Mn spectra do not support a dominant stacking-induced Mn-valence change, while the subtle O K pre-edge differences are consistent with modified bonding or orbital hybridization. Together with Fig. 3 of the main text, these observations identify distinct interfacial environments in the two stacks.

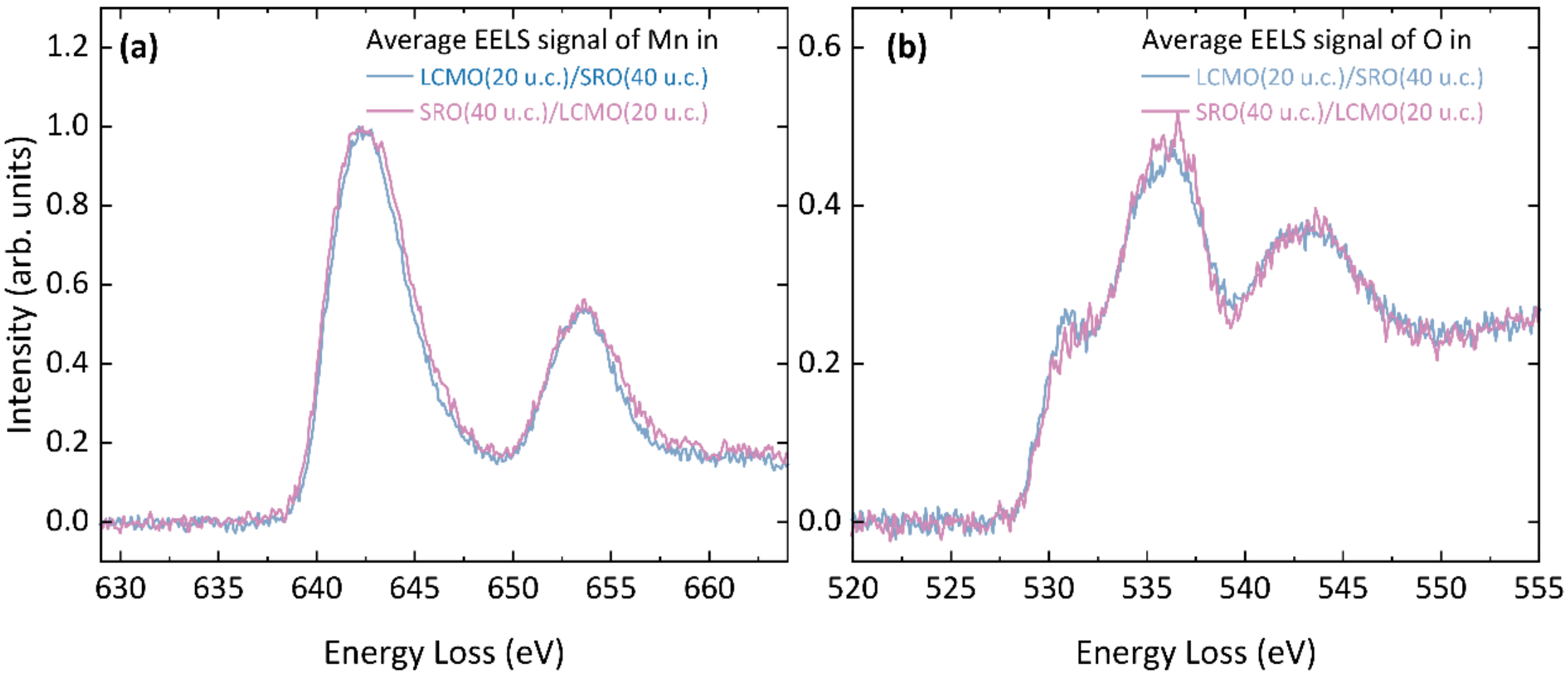

**FIG. S4. Mn $L_{2,3}$-edge and O K-edge spectra.** Averaged EELS spectra of **(a)** the Mn $L_{2,3}$ edge and **(b)** the O K edge from comparable LCMO regions in LCMO(20 u.c.)/SRO(40 u.c.) (blue) and SRO(40 u.c.)/LCMO(20 u.c.) (pink). No detectable rigid edge shift is resolved; the O *K* pre-edge exhibits subtle line-shape differences.

## III. Electrical transport and magnetic measurements

Electrical transport was measured in a Quantum Design Physical Property Measurement System. Each film was cut into a $2.5 \times 5$ $mm^2$ rectangle for transport and a $2.5 \times 2.5$ $mm^2$ piece for magnetic measurements. The transport specimens were not patterned into Hall-bar devices. An AC current was applied along the long edge of the rectangular specimen. Longitudinal and transverse voltages were measured parallel and perpendicular to the current, respectively, to obtain $R_{xx}$ and $R_{xy}$. Unless stated otherwise, the magnetic field was applied perpendicular to the film plane, with the positive field direction pointing out of the film plane.

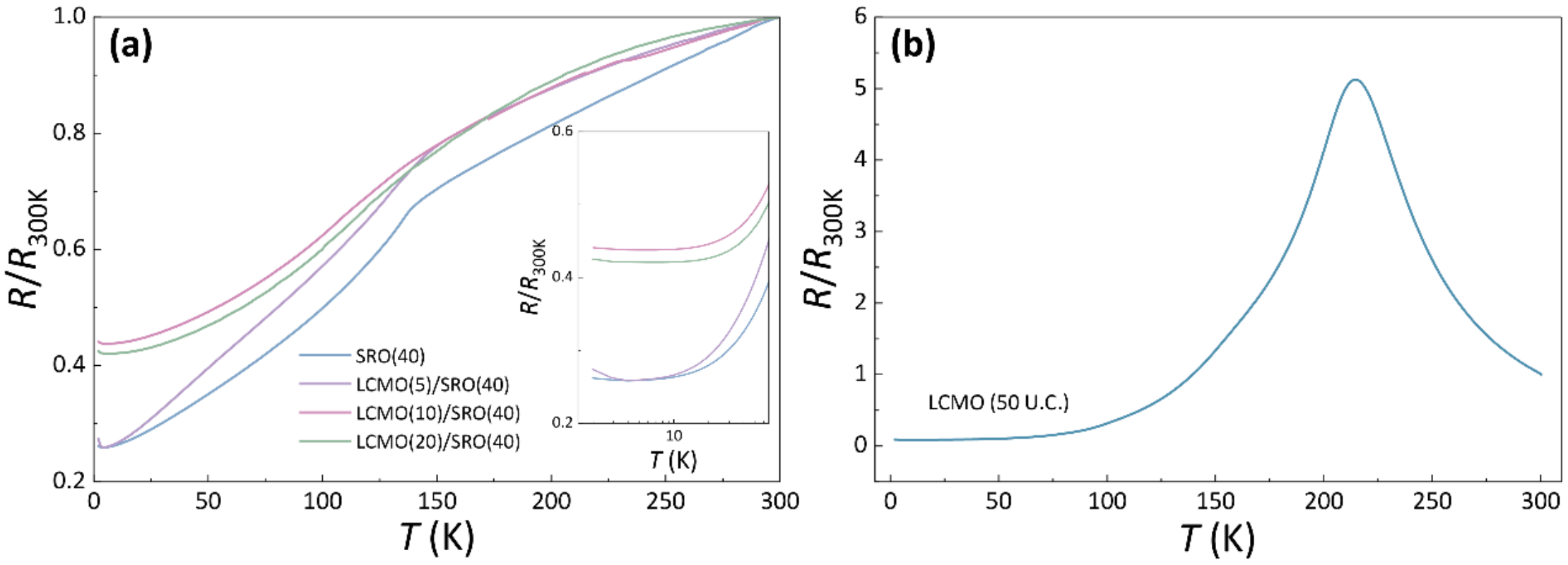

**FIG. S5. Longitudinal transport in LCMO/SRO. (a)** Normalized longitudinal resistance $R_{xx}(T)/R_{xx}(300 \text{ K})$ of the SRO(40 u.c.) reference and LCMO($x$ u.c.)/SRO(40 u.c.) with $x$ = 5, 10, and 20. Inset: enlarged low-temperature region. **(b)** Normalized longitudinal resistance of a single-layer LCMO(50 u.c.) film on STO.

Figure S5(a) compares the normalized longitudinal resistance $R_{xx}(\text{T})/R_{xx}(300\text{K})$ of the 40-u.c. SRO reference sample and LCMO(x u.c.)/SRO(40 u.c.) heterostructures with x = 5, 10, and 20. Their broadly similar temperature dependences are consistent with a substantial SRO conduction channel. The inset resolves the low-temperature behavior, where no pronounced resistance upturn is observed. This provides no evidence for a substantial Kondo-like contribution from magnetic-defect scattering within the measured temperature range. Figure S5(b) shows the single-layer LCMO(50 u.c.) reference, whose pronounced resistance maximum and weaker metallic behavior contrast with those of SRO. The heterostructures largely retain the temperature dependence of the SRO reference [Fig. S5(a)], suggesting that longitudinal transport is dominated by the SRO layer, with LCMO providing only a minor parallel-conduction contribution. The normalized resistance curves support this qualitative assignment but do not determine the individual layer current fractions.

Full Hall loops were measured between $\mu_0 H$ = -3 and +3 T. The transverse response is reported as Hall resistance $R_{xy}$, and the field coordinate is $\mu_0 H$ in tesla. Figure S6 presents the temperature-dependent Hall loops of the LCMO(x u.c.)/SRO(40 u.c.) thickness series, complementing the 8- and 10-u.c. datasets shown in Figs. 1(g) and 2(a) of the main text. These measurements provide the experimental basis for the temperature–LCMO-thickness phase diagram in Fig. 2(b). The background colors schematically represent the sign and relative magnitude of the conventional AHE, without assigning numerical resistance or resistivity values. The stars mark measured thickness–temperature points with resolved THE-like anomalies. The background shading does not represent the magnitude or an interpolation of the THE-like response. Figure S7 presents the reversed SRO/LCMO stacks as controls.

To extract the saturated anomalous Hall resistivity $\rho_{\mathrm{AHE}}$ in Fig. 2(f) of the main text, the linear ordinary Hall contribution was determined by fitting the high-field response and subtracted from the measured Hall resistance. The resistivity conversion uses the total nominal heterostructure thickness, including the 3-u.c. STO spacer where present, and thus yields an effective heterostructure resistivity. The measured $R_{xy}$ loops are displayed without subtracting the ordinary Hall background. Retaining this background shows that the high-field Hall slope does not reverse sign across the AHE sign-reversal temperature or near the emergence of the THE-like humps, indicating no corresponding reversal of the effective ordinary Hall coefficient. This is consistent with the absence of a change in the dominant carrier type in these regimes.

Minor Hall loops probe the field-history dependence of the anomaly, using the turning field $H_{\mathrm{turn}}$ to select reversal paths before, within, and beyond the characteristic switching regions. Figure 1(g) of the main text presents the 8-u.c. LCMO/40-u.c. SRO specimen at 90 K. Neighboring traces are vertically shifted by 0.05 Ω, with the same offset applied to both branches of each loop. These display offsets do not change the turning fields, switching fields, or the comparison of a recovered segment with its corresponding full-loop branch.

Magnetic measurements were performed in a Quantum Design Magnetic Property Measurement System with the field along OOP [001] or IP [100]. Temperature-dependent magnetization was recorded on warming in $\mu_0 H$ = 0.01 T after cooling in 1 T. Hysteresis loops were measured over the indicated field ranges with finer field steps through reversal. The diamagnetic STO-substrate contribution was subtracted from the magnetic data. The thermomagnetic signal in Fig. 1(f) of the main text is volume-normalized magnetization M=m/V, where V is the nominal film volume of the LCMO(8 u.c.)/SRO(40 u.c.) specimen, calculated from its measured area and the combined physical thickness of the LCMO and SRO layers. The hysteresis data in Fig. 4 and Fig. S8 are reported as magnetic moment $m(\mu_0 H)$.

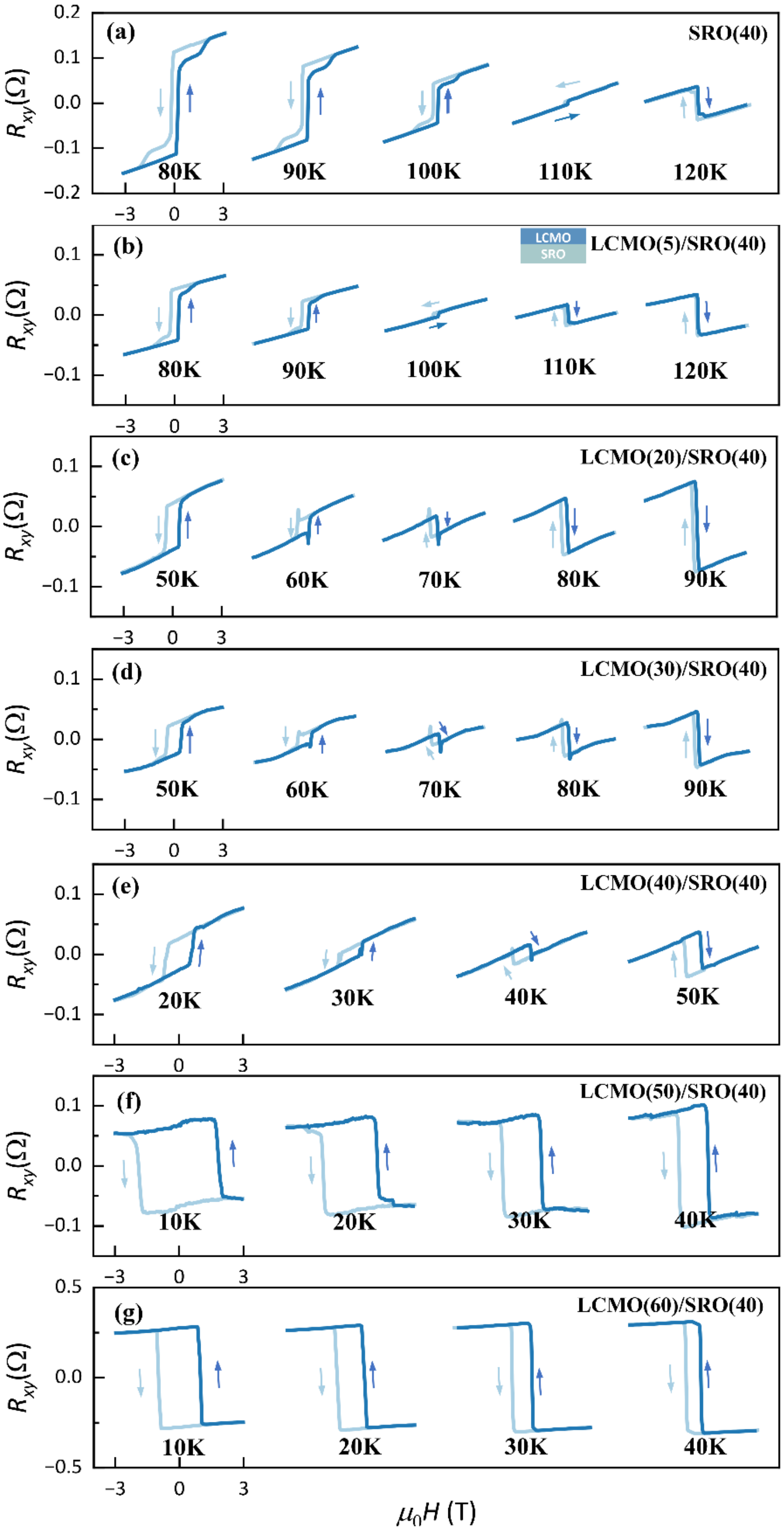

**FIG. S6. Thickness and temperature dependence of the LCMO/SRO Hall response.** Hall resistance $R_{xy}(H)$ of LCMO($x$ u.c.)/SRO(40 u.c.) at the indicated temperatures, with **(a)** $x = 0$, **(b)** 5, **(c)** 20, **(d)** 30, **(e)** 40, **(f)** 50, and **(g)** 60; $x = 0$ denotes the SRO reference. Each loop spans $\mu_0 H = \pm 3$ T. Successive curves are shifted horizontally by 10 T; arrows indicate sweep directions. The ordinary Hall background is retained. Insets: stacking schematics.

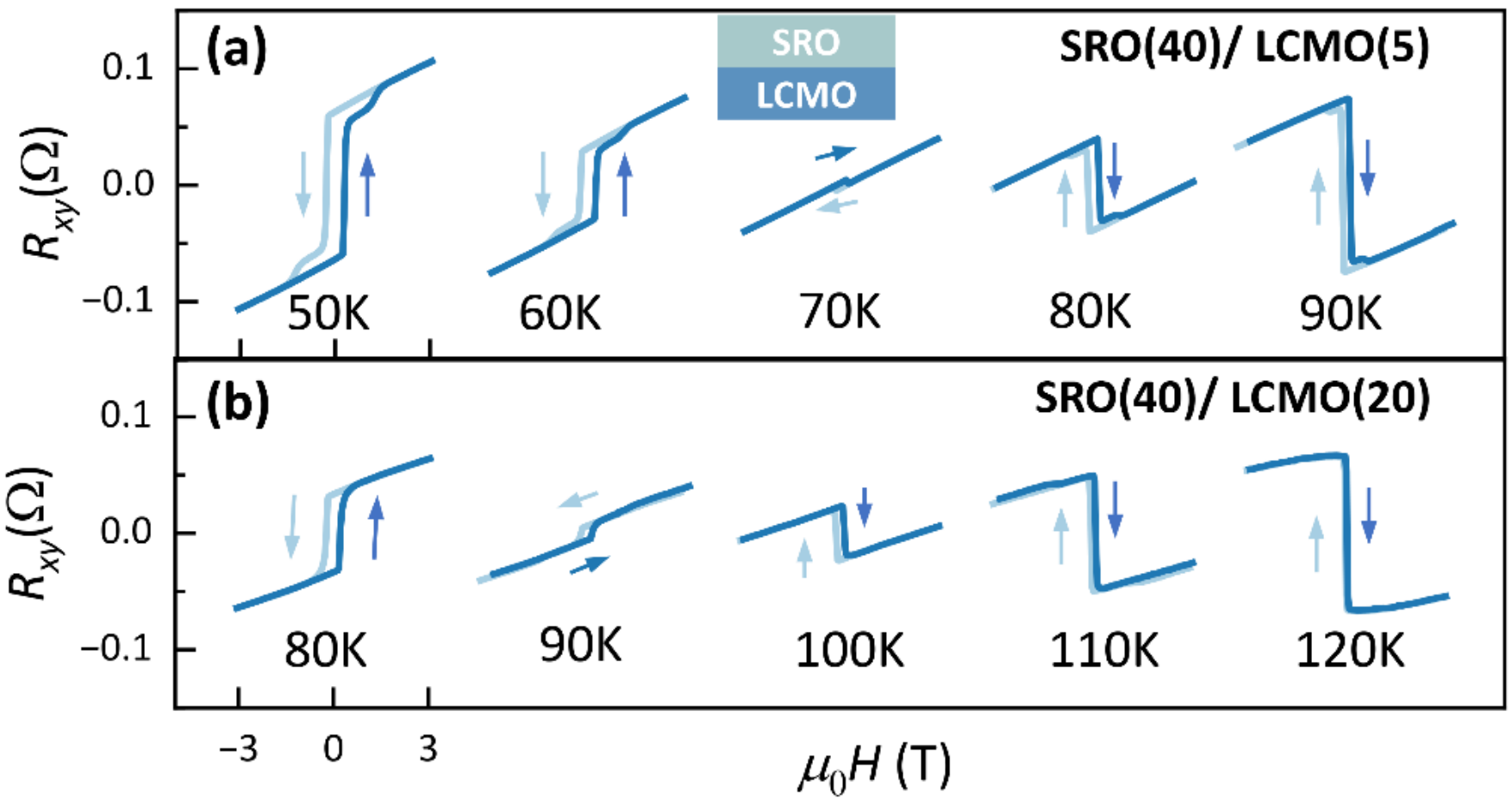

**FIG. S7. Hall response of the reversed SRO/LCMO stacks.** Hall resistance $R_{xy}(H)$ of **(a)** SRO(40 u.c.)/LCMO(5 u.c.) and **(b)** SRO(40 u.c.)/LCMO(20 u.c.) at the indicated temperatures. Each loop spans $\mu_0 H = \pm 3$ T. Successive curves are shifted horizontally by 10 T; arrows indicate sweep directions. The ordinary Hall background is retained. Insets: stacking schematics.

The derivative $\mathrm{d}m/\mathrm{d}(\mu_0 H)$ in Fig. 4 was evaluated numerically from the magnetic moment–field data without smoothing. Magnetic moment is reported in $\mathrm{A \cdot m^2}$, volume-normalized magnetization in $\mathrm{kA \cdot m^{-1}}$, and $\mathrm{d}m/\mathrm{d}(\mu_0 H)$ in $\mathrm{A \cdot m^2 \cdot T^{-1}}$. The corresponding axis multipliers are indicated in each panel.

## IV. Magnetic reconstruction

Figures S8(a) and S8(b) compare OOP and IP magnetic hysteresis loops of LCMO(20 u.c.)/SRO(40 u.c.) between 50 and 80 K. Successive temperature traces are vertically offset for clarity. The OOP loops contain low-field bump/dip features during reversal, whereas the IP loops are comparatively smooth. This orientation dependence indicates a nonrigid reversal process that is not captured by uniform rotation of a single moment.

Figure S8(c) compares the OOP and IP magnetic hysteresis loops at 60 K, the same sample and temperature used in Fig. 4 of the main text. Figure S8(d) enlarges the boxed low-field region. For both sweep directions, the onset of the OOP bump/dip coincides with the corresponding IP coercive field, as marked by the colored circles and vertical dotted lines. This correspondence supports a nonrigid, exchange-spring-like response: reversal of the predominantly IP Mn moments forces the interfacial Ru moments to reorient through antiparallel Mn–Ru coupling, while Ru moments farther from the interface remain constrained by the OOP anisotropy of SRO. The resulting interfacial reconfiguration produces the low-field OOP feature and contributes to a staged reversal of the coupled magnetic structure.

Figure S8(e) illustrates this exchange-spring-like canting [46–52,57]. Antiparallel Mn–Ru coupling favors interfacial Ru moments opposite to the predominantly IP Mn moments, whereas the OOP anisotropy of SRO favors alignment toward the film normal away from the interface. Competition between these tendencies allows a depth-dependent canted profile, providing the magnetic background for the proposed noncoplanar state discussed in the main text. The labels $\boldsymbol{S}_1$ and $\boldsymbol{S}_2$ mark inequivalent Ru spin directions, and $\boldsymbol{D}_{12}$ denotes a possible local DMI vector. The drawing illustrates the proposed exchange-spring-like reconstruction, not a measured spin texture.

Figure 4 of the main text separates this low-field magnetic response from the higher-field feature accompanying the THE-like Hall anomaly. The Hall hump/dip near $|\mu_0 H| \approx 0.30$ T accompanies a maximum in $\mathrm{d}m/\mathrm{d}(\mu_0 H)$, whereas the exchange-spring-like response appears closer to zero field. The two field scales distinguish the formation or reorientation of a canted background from the later reversal interval associated with the Hall-active configuration. Their correspondence in both sweep directions links the Hall anomaly to magnetic reconstruction, but does not by itself determine the microscopic spin arrangement.

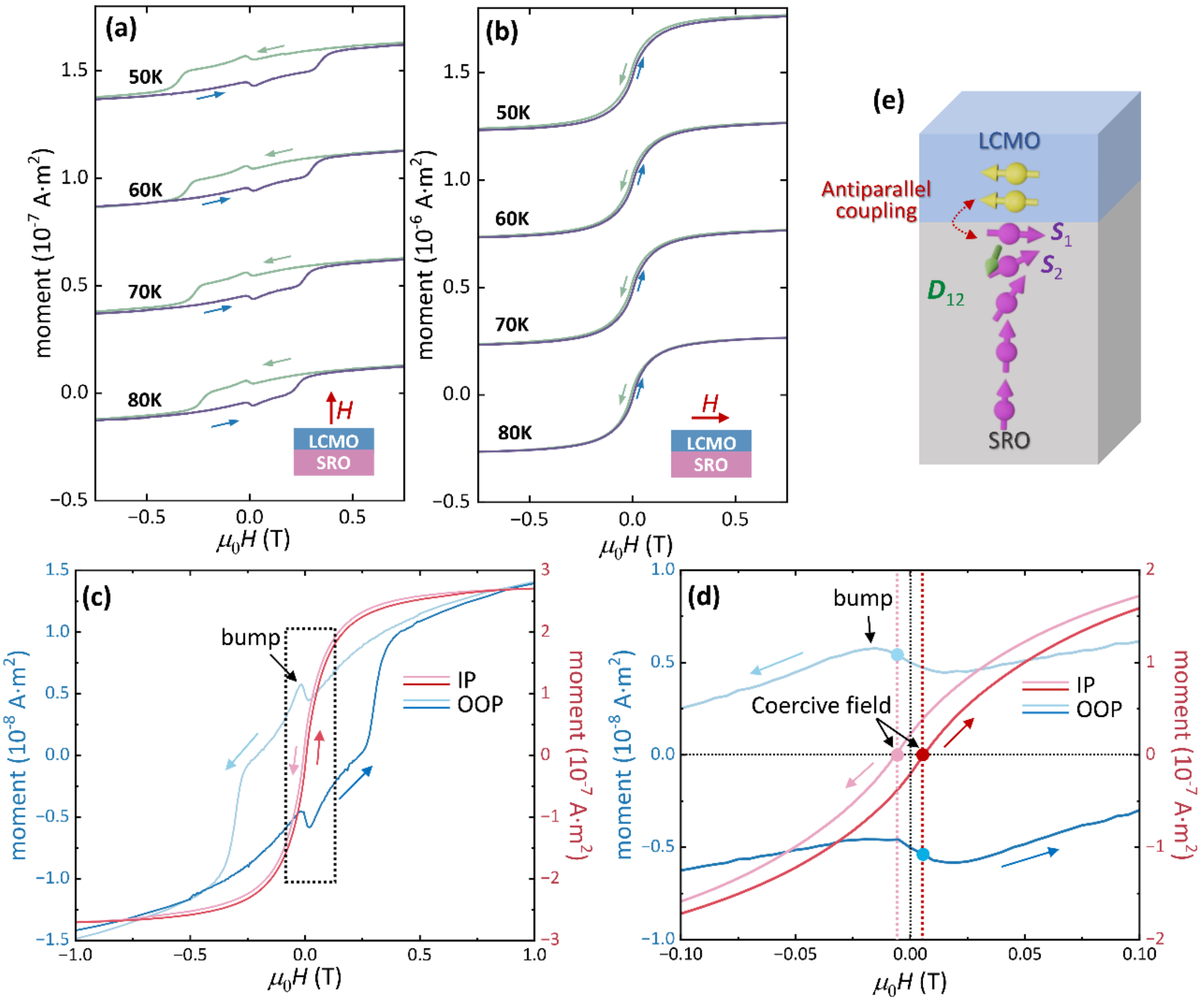

**FIG. S8. Magnetic reconstruction in LCMO/SRO. (a)** OOP and **(b)** IP magnetic hysteresis loops $m(\mu_0 H)$ of LCMO(20 u.c.)/SRO(40 u.c.) from 50 to 80 K. Successive curves are vertically offset for clarity; insets: stacking schematics with field orientations. **(c)** OOP (blue, left axis) and IP (pink/red, right axis) $m(\mu_0 H)$ at 60 K. **(d)** Enlarged view of the dotted box in **(c)**. Colored circles and vertical dotted lines mark the coincidence of the OOP bump/dip onset with the IP coercive fields. **(e)** Schematic exchange-spring-like magnetic reconstruction during reversal. Yellow and magenta arrows denote Mn and Ru moments, respectively; $\boldsymbol{S}_1$ and $\boldsymbol{S}_2$ mark inequivalent Ru spin directions, and the green $\boldsymbol{D}_{12}$ denotes a possible local DMI vector. Arrows indicate sweep directions in **(a)–(d)**.

## V. Scalar spin chirality and the topological Hall response

The scalar spin chirality of three local spins is defined, as in the main text, by

$$\chi_{ijk} = \boldsymbol{S}_i \cdot (\boldsymbol{S}_j \times \boldsymbol{S}_k). \tag{S1}$$

A nonzero $\chi_{ijk}$ indicates that the three spins are noncoplanar. For the geometric description, we use the unit spin directions $\boldsymbol{n}_i = \boldsymbol{S}_i/|\boldsymbol{S}_i|$. The corresponding dimensionless chirality is

$$\tilde{\chi}_{ijk} = \boldsymbol{n}_i \cdot (\boldsymbol{n}_j \times \boldsymbol{n}_k) = \frac{\chi_{ijk}}{|\boldsymbol{S}_i||\boldsymbol{S}_j||\boldsymbol{S}_k|}. \tag{S2}$$

For an electron whose spin adiabatically follows the local spins, motion around an oriented triangular plaquette produces a geometric phase $\gamma_{ijk} = \Omega_{ijk}/2$, where $\Omega_{ijk}$ is the solid angle subtended by the three unit spin directions [62,63]. Its relation to scalar chirality is

$$\Omega_{ijk} = 2\mathrm{arg}\left(1 + \boldsymbol{n}_i \cdot \boldsymbol{n}_j + \boldsymbol{n}_j \cdot \boldsymbol{n}_k + \boldsymbol{n}_k \cdot \boldsymbol{n}_i + i\tilde{\chi}_{ijk}\right). \tag{S3}$$

This geometric phase corresponds to an emergent magnetic flux through the same plaquette [1-4,6,63],

$$\Phi_{ijk}^{\mathrm{em}} = \frac{\Phi_0}{2\pi}\gamma_{ijk} = \frac{\Phi_0}{4\pi}\Omega_{ijk}, \quad \Phi_0 = \frac{h}{e}. \tag{S4}$$

Here $e$ is the positive elementary charge. Summing the local fluxes over the interfacial area $A_{xy}$ gives the area-averaged emergent field normal to the film,

$$\langle B_{\mathrm{em}}^{z} \rangle = \frac{1}{A_{xy}} \sum_{\triangle_{\mathrm{xy}}} \Phi_{ijk}^{\mathrm{em}} = \frac{\Phi_0}{4\pi A_{xy}} \sum_{\triangle_{\mathrm{xy}}} \Omega_{ijk}. \tag{S5}$$

The sum runs over triangular plaquettes in the interfacial plane. This effective magnetic field acts on spin-polarized carriers and gives a topological Hall resistivity [3,6,64],

$$\rho_{xy}^{\mathrm{THE}} \simeq P R_0 \langle B_{\mathrm{em}}^{z} \rangle. \tag{S6}$$

Here $P$ is the transport spin polarization and $R_0$ is the ordinary Hall coefficient. In LCMO/SRO, the exchange-spring-like magnetic reconstruction discussed in the main text provides the basis for noncoplanar interfacial spins. Their scalar chirality generates an emergent field and thereby supplies a microscopic origin for the THE-like response within the proposed mechanism.

## VI. Temperature window and exchange-spring interpretation

The THE-like anomaly appears only within a narrow temperature window near the AHE sign-reversal boundary [Fig. 2(b) of the main text]. Within the picture proposed in the main text, a transient noncoplanar state is stabilized at the interface by interfacial Mn–Ru coupling acting in concert with competing anisotropies and symmetry-allowed chiral interactions. Its appearance also requires a field-driven magnetic reversal path that accesses this intermediate state. At higher temperatures, the interfacial coupling weakens, whereas at lower temperatures, the intermediate state is suppressed; in either limit, the Hall anomaly vanishes. The finite temperature window thus reflects the conditions for stabilizing the noncoplanar configuration during magnetic reversal.

An exchange-spring interpretation has also been proposed for THE-like anomalies in $Nd_{0.6}Sr_{0.4}MnO_3/SrRuO_3$ heterostructures [65]. For the NS-SR-23 sample, the discussion compares a Hall hump at 120 K with magnetization features at 75 K. Although temperature-dependent magnetic measurements are presented, this comparison does not directly establish the magnetic configuration accompanying the Hall anomaly at the same temperature. No minor-loop measurements were reported to test the alternative explanation based on independently switching AHE components. Moreover, exchange-spring canting can remain coplanar with zero scalar spin chirality and therefore does not, by itself, establish a noncoplanar origin of the Hall anomaly.

In the present work, the interface controls and minor-loop measurements provide further constraints on the origin of the THE-like anomaly. The weakened conventional AHE near its sign reversal improves the visibility of an additional Hall contribution, but the sign reversal alone is not sufficient. The reversed SRO(40)/LCMO(10) stack still exhibits an AHE sign change, yet without any comparable THE-like hump [Fig. 2(c)]. Inserting a 3-u.c. STO spacer eliminates the THE-like humps in both stacking sequences, whereas the overall AHE behavior—including the sign changes—remains essentially unchanged [Figs. 2(d)–2(f)]. The disappearance of the humps, despite the persistence of the conventional AHE, supports the central role of interfacial coupling in stabilizing the proposed noncoplanar state.

The minor-loop measurements further reveal the field-history dependence of the anomaly [Fig. 1(g)]. Deeper excursions of the turning field progressively access the hump regions, allowing partial recovery of the features while the recovered portions follow the corresponding full-loop branches. Once fully activated, their field, width, and amplitude remain essentially unchanged within experimental resolution. Field history thus controls the recovery of the anomaly while preserving its characteristic profile, in contrast to the evolving superposition of independently switching AHE components illustrated in Fig. 1(b). This behavior supports the field-driven interfacial reconstruction proposed in the main text, in which a transient noncoplanar state develops during magnetic reversal.